\documentclass[
twocolumn]{aastex701}

\usepackage{amsmath, amssymb}

\begin{document}

\title{An Excess of {\it Gaia} Giant Planets in Systems of Small Inner Planets}

\author[0000-0001-9985-0643]{Caleb Lammers}
\affiliation{Department of Astrophysical Sciences, Princeton University, 4 Ivy Lane, Princeton, NJ 08544, USA}
\email{caleb.lammers@princeton.edu}

\author[0000-0001-9480-8526]{Juan I.\ Espinoza-Retamal}
\altaffiliation{51 Pegasi b Fellow}
\affiliation{Department of Astrophysical Sciences, Princeton University, 4 Ivy Lane, Princeton, NJ 08544, USA}
\email{jiespinozar@princeton.edu}

\author[0000-0002-4265-047X]{Joshua N.\ Winn}
\affiliation{Department of Astrophysical Sciences, Princeton University, 4 Ivy Lane, Princeton, NJ 08544, USA}
\email{jnwinn@princeton.edu}

\shorttitle{DR4: inner planets and outer giants}
\shortauthors{Lammers et al.}

\begin{abstract}

Do the conditions that favor the formation of giant planets also promote the formation of small, close-in planets? We investigated this question using time-series astrometry from {\it Gaia} DR4, by searching for outer giant planets around $290$ K-type stars with small transiting planets (or candidates) from {\it TESS}, and $2900$ carefully matched control stars. We detected outer giant planet candidates around $2.4$\% of the {\it TESS} targets and $0.9$\% of the control stars, with masses mainly between $1$ and $15~M_\mathrm{J}$ and orbital separations between $1$ and $4$~AU. The results imply an enhancement in the occurrence of outer giants around stars with small inner planets, $P(\mathrm{OG}\,{|}\,\mathrm{ISP})/P(\mathrm{OG})\,{=}\,2.7^{+1.4}_{-1.0}$, with a $98$\% probability that the enhancement factor exceeds unity. There is evidence for even larger enhancements among metal-rich stars ([Fe/H]\,${\gtrsim}\,0$), stars hosting sub-Neptunes instead of super-Earths, and for more massive outer giants (${\gtrsim}\,5\,M_\mathrm{J}$). Our results provide independent support for the positive association inferred from Doppler surveys, and pose a challenge for models in which giant-planet formation generally inhibits the assembly of small inner planets.

\end{abstract}


\section{Introduction}
\label{sec:intro}

In many planetary systems, far-out, giant planets possess the bulk of the planetary mass, angular momentum, and orbital energy. For this reason, giant planets may have a strong influence on the formation and evolution of inner planetary systems. Giant planets can regulate the inward flow of solids through a protoplanetary disk, impede the migration of planetary embryos, and perturb the orbits of other planets \citep{Batygin&Laughlin2008, Izidoro2015, Lambrechts2019}. These effects could inhibit the formation or survival of small inner planets. On the other hand, the conditions that are conducive to giant-planet formation, such as a large initial inventory of solids, might also allow for the formation of small planets \citep{Chachan&Lee2023}. One way to test these ideas is to determine whether small inner planets and outer giants tend to coexist more or less frequently than would be expected if their occurrences were independent.

Transit surveys, especially {\it Kepler} \citep{Borucki2010} and {\it TESS} \citep{Ricker2015}, have discovered thousands of small, close-in planets, but are much less sensitive to long-period giants. Doppler surveys have compensated for this limitation by detecting hundreds of outer giants, including giant companions around stars with known inner planets. Studying such systems, \citet{Zhu&Wu2018} and \citet{Bryan2019} found that cold Jupiters ($m_p\,{\gtrsim}\,0.3\,M_\mathrm{J}$; $a\,{\gtrsim}\,1$\,AU) are approximately three times more common around stars hosting small inner planets ($1\,R_\oplus\,{<}\,R_p\,{<}\,4\,R_\oplus$; $a\,{\lesssim}\,1$\,AU) than around field stars. Several subsequent studies have also found evidence for a positive association \citep[e.g.,][]{Herman2019, Rosenthal2022, Gajendran2024, VanZandt2025, Liu2026}, although others have found no significant association \citep{Bonomo2023, Ruggieri2026}.

\begin{figure*}
\centering
\includegraphics[width=0.95\textwidth]{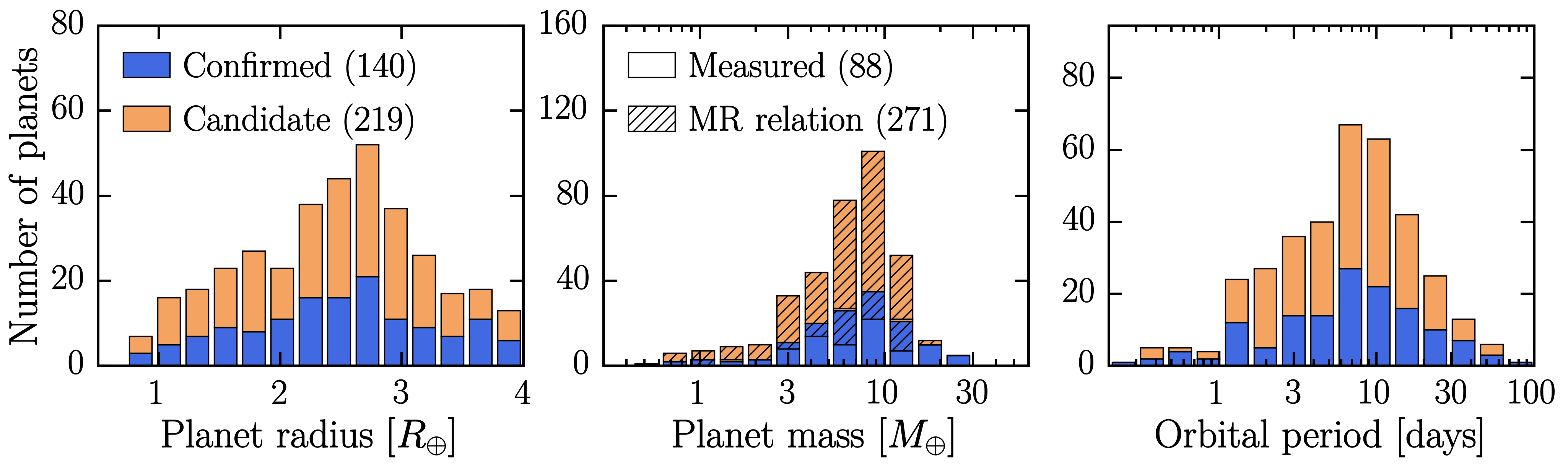}
\caption{Properties of the TOIs in our sample, which consists of $140$ confirmed planets and $219$ candidates with $R_p\,{<}\,4\,R_\oplus$ and $P_\mathrm{orb}\,{<}\,100$\,days. Mass measurements are available for $88$ of the confirmed planets; for the rest, masses were estimated using the \citet{Chen&Kipping2017} mass-radius relation. The inner planets have radii $R_p\,{\approx}\,1$\,--$4\,R_\oplus$, masses $m_p\,{\approx}\,1$\,--$15\,M_\oplus$, and periods $P_\mathrm{orb}\,{\approx}\,1$\,--\,$40$\,days ($95$\% ranges).}
\label{fig:planet_properties}
\end{figure*}

The disparate results might be related to differences in the properties of the stars under consideration. \citet{Zhu2024} pointed out that the association appears to be strongest for metal-rich stars, potentially explaining the lack of association found by \citet{Bonomo2023}, whose sample consisted mainly of stars with subsolar metallicities. \citet{Bryan&Lee2024} corroborated the metallicity dependence. \citet{Bonomo2025} and \citet{Bryan&Lee2025} explored the additional dependence on stellar mass, finding evidence for a stronger association around more massive, metal-rich stars ($1.0$\,--\,$1.2\,M_\odot$ and $\mathrm{[Fe/H]\,{>}\,0.1}$). The strength of the association might also depend on the planet properties: \citet{LefevreForjan2025} found the association to be strongest for Saturn-mass outer planets, while \citet{Chen2026} found the strongest association
for sub-Neptune-sized inner planets.

Previous investigations into the connection between inner small planets (ISP) and outer giants (OG) have faced two methodological challenges. Firstly, many have relied on heterogeneous samples of inner planets discovered in different surveys with different selection biases. Secondly, measurements of the conditional occurrence rate $P(\mathrm{OG}\,{|}\,\mathrm{ISP})$ have often been compared with measurements of the base rate $P(\mathrm{OG})$ drawn from other studies. Differences in the properties of the stars that were surveyed, such as the fraction of stars with close stellar companions, could give rise to an apparent association between inner and outer planets (see Appendix~\ref{sec:stellar_companions}).

{\it Gaia} Data Release 4 (DR4; \citealt{DR4content}) provides an opportunity to overcome these limitations and investigate the association using an independent technique. DR4 includes $5.5$~years of time-series astrometry with sufficient precision to detect super-Jupiters around nearby stars \citep{Perryman2014, Lammers&Winn2026}. An important advantage of {\it Gaia} is that stars were observed relatively homogeneously and without regard to whether planets were already known to exist. We used the database of {\it TESS} Objects of Interest (TOIs) to identify stars with small inner transiting planets or planet candidates, constructed a control sample of stars with similar properties -- including parameters affecting astrometric search sensitivity -- and performed an identical search for outer giants in both samples. We focused on K dwarfs, for which stellar binaries that masquerade as planetary systems can be identified reliably without additional observations. The comparison of the TOI and control samples allowed us to measure the association between inner small planets and outer giants without explicitly modeling {\it Gaia}'s planet-detection efficiency.

\begin{figure*}
\centering
\includegraphics[width=0.95\textwidth]{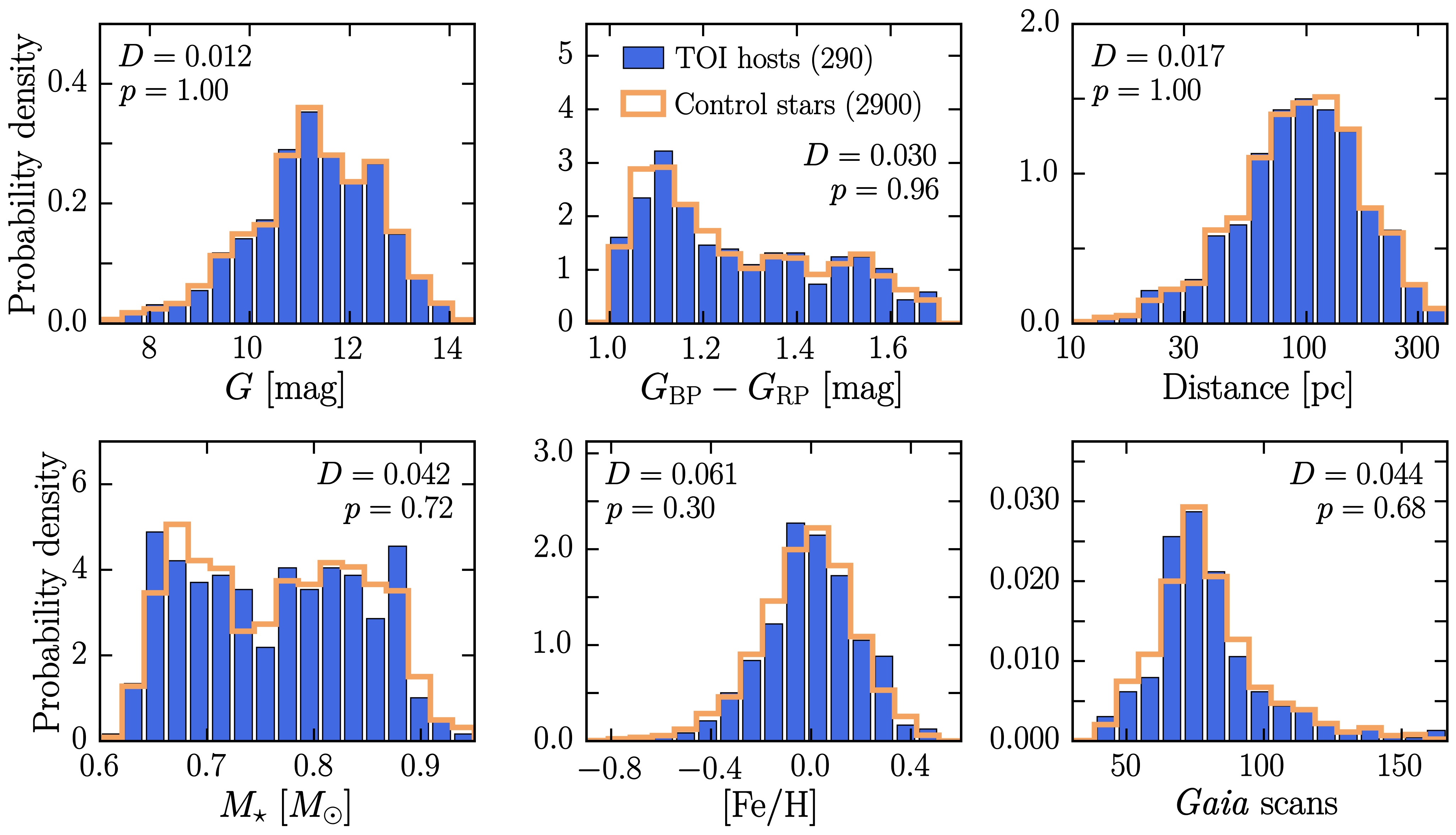}
\caption{Properties of the TOI host stars and matched control stars. The $290$ TOI stars span $G\,{\approx}\,8$\,--\,$13$, with masses $0.6$\,--\,$0.9\,M_\odot$ and distances $20$\,--\,$300$\,pc. The $2900$ control stars consist of $10$ stars for each TOI, chosen to have similar $G$-band magnitudes, {\it Gaia} colors, distances, and sky positions. As a result, these distributions are very similar for the TOI and control samples. KS test statistics ($D$) and $p$-values are reported in each panel. The TIC estimates of stellar masses also agree well. Both samples were observed by {\it Gaia} comparably often, thanks to their similar sky positions.}
\label{fig:TOIs_and_controls}
\end{figure*}

\section{Transiting planet and control samples}
\label{sec:sample}

Below, we describe the sample of TOIs and matched control stars.

\subsection{The TOI sample}
\label{sec:TOIs}

{\it Gaia}'s all-sky observing strategy and sensitivity to planets around nearby, bright stars make its astrometric survey highly complementary to the {\it TESS} transit survey. According to forecasts of the {\it Gaia} DR4 planet yield, astrometric detections of planetary-mass companions are unlikely beyond ${\approx}\,400$~pc \citep{Lammers&Winn2026}. We downloaded the TOI list\footnote{\url{https://exofop.ipac.caltech.edu/tess/}, accessed November 2026.}, which contained $6753$ confirmed planets and planet candidates. To select stars with small inner planets that are suitable for a {\it Gaia} planet search, we applied four criteria: $R_p\,{<}\,4\,R_\oplus$, $P\,{<}\,100$\,days, $d\,{<}\,400$\,pc, and $0.6\,{<}\,G\,{-}\,G_\mathrm{RP}\,{<}\,0.9$.
The color criterion restricts the sample to K1.5-K9 dwarfs, for which
{\it Gaia} colors and luminosities cleanly separate single stars from near-twin binaries \citep{Segransan2026}. Such binaries can produce astrometric signals that mimic those of giant planets. The restricted sample had $324$ members. 

Before proceeding, we sought to identify and remove close stellar binaries, which are known to have a lower occurrence of planets (see Appendix~\ref{sec:stellar_companions}). We removed TOI stars for which:
\begin{itemize}
    \item there was a DR4 non-single-star (NSS) solution with a stellar companion \citep{Arenou2026};
    \item \texttt{rv\_chisq\_pvalue}\,${<}\,0.01$ and \texttt{rv\_renormalised\_gof}\,${>}\,4$, indicating large-amplitude RV variability;\footnote{As suggested in the {\it Gaia} DR4 documentation (\url{gea.esac.esa.int/archive/documentation/GDR4/}).}
    \item the summary statistics \texttt{RUWE} or \texttt{ipd\_frac\_multi\_peak} suggested binarity (same criteria as in Appendix~\ref{sec:stellar_companions});
    \item there was a {\it Gaia} source with a consistent parallax and a projected separation $s\,{<}\,200$\,AU.
\end{itemize}
These cuts removed $34$ probable-binary systems. Although the main purpose of this step was to ensure consistency with the control sample, for which the same criteria were applied, removing close binaries offers the secondary benefit of removing some TOIs that are likely to be binary-related false positives. The resulting TOI sample contains $290$ stars, $241$ of which are associated with a single TOI and $49$ of which have multiple TOIs, for a total of $359$ planets and planet candidates.

The sample contains a mix of super-Earth and sub-Neptune-sized planets, with masses generally below $20~M_\oplus$ and orbital periods primarily between $1$ and $40$~days (see Figure~\ref{fig:planet_properties}). Although $219$ of the TOIs are not yet confirmed planets, the false-positive rate is expected to be relatively low for TOIs in this range of planet sizes and orbital periods \citep[e.g.,][]{Giacalone2021}. Figure~\ref{fig:TOIs_and_controls} shows the properties of the TOI stars. They are primarily bright ($G\,{\approx}\,8$\,--\,$13$) K-type dwarfs with a median distance of $96$~pc. These stars are ideal {\it Gaia} targets.

\subsection{Matched control sample}
\label{sec:control}

For comparison with the inner-planet-hosting stars, we constructed a set of field stars that resemble the TOI sample. The ``control stars''
were drawn from targets with $0.6\,{<}\,G\,{-}\,G_\mathrm{RP}\,{<}\,0.9$ in {\it Gaia} DR4's source catalog. All stars flagged as possible binaries by the criteria listed in Section~\ref{sec:TOIs} were disqualified. For each of the $290$ TOIs, we ranked all possible control stars according to a similarity metric,
\begin{align}
    \mathcal{D}^2 = &\left(\frac{\Delta G}{0.05}\right)^2 + \left(\frac{\Delta (G_\mathrm{BP} - G_\mathrm{RP})}{0.05}\right)^2 \nonumber \\+ &\left(\frac{\Delta \varpi/\varpi}{0.10} \right)^2 + \left(\frac{\delta}{20^\circ}\right)^2,
\end{align}
where $\Delta$ represents the difference calculated with respect to the TOI star; $G$, $G_\mathrm{BP}$ and $G_\mathrm{RP}$ are {\it Gaia}'s photometric bands; $\varpi$ is the parallax; and $\delta$ is the angular separation between the TOI and potential control stars. We selected ten control stars for each TOI star by sorting all eligible TOI-control pairs in order of increasing $\mathcal{D}$ and assigning control stars in that order, subject to the restriction that each control star could be used only once. We excluded the $290$ TOI stars from Section~\ref{sec:TOIs} but otherwise selected control stars irrespective of any previous knowledge about their planetary systems. Figure~\ref{fig:TOIs_and_controls} shows that the TOI stars and the control stars indeed have similar distributions of $G$-band magnitudes, $G_\mathrm{BP}\,{-}\,G_\mathrm{RP}$ colors, distances, and stellar masses tabulated in the {\it TESS} Input Catalog \citep{Stassun2019}.

Stellar metallicity is an important property that was not explicitly matched, due to our imperfect knowledge of the stars' metallicities. Nonetheless, we tried to gather homogeneous metallicity measurements for as many stars as possible. For $69$\% of the sample, metallicities are available from {\it Gaia}'s medium-resolution spectrograph \citep{RecioBlanco2023}, i.e., DR4 includes ``GSP-Spec'' metallicities without quality flags. Another $23$\% of the sample has metallicities in \citet{Zhang2023}'s catalog, based on {\it Gaia}'s low-resolution DR3 spectra supplemented by data from 2MASS and {\it WISE}. Stars with metallicity measurements from both sources agree well, with a mean offset of $-0.02$ and a scatter of $0.09$.

Based on these catalogs, the metallicities of the TOI and control stars are similar (see Figure~\ref{fig:TOIs_and_controls}). For stars with {\it Gaia} GSP-Spec metallicities, the difference in mean [Fe/H] between the two samples is $0.013\,{\pm}\,0.014$, and a two-sample KS test gives a $p$-value of $0.30$. Similarly, using the metallicities from \citet{Zhang2023}, the mean difference is $0.009\,{\pm}\,0.014$ and the KS test gives $p\,{=}\,0.60$.  Even if giant-planet occurrence depends steeply on metallicity, $f\,{\propto}\, 10^{3\,{\rm [Fe/H]}}$ \citep{Fischer&Valenti2005, Guo2017, Petigura2018}, the measured difference in mean metallicity would translate into differences in occurrence of only ${\sim}\,10$\%. Thus, the slight metallicity difference between the samples is unlikely by itself to account for a substantial enhancement in giant-planet occurrence.

\section{Analysis}
\label{sec:analysis}

This section describes our planet search process, the candidates, and our occurrence rate findings.

\subsection{Searching for giants with {\it Gaia}}
\label{sec:Gaia_planets}

For each star, we collected the {\it Gaia} DR4 along-scan positions and uncertainties, scan angles, and parallax factors \citep{Hernandez2026}. We combined the individual CCD measurements used in the {\it Gaia} Astrometric Global Iterative Solution into consolidated field-of-view transit measurements, using inverse-variance weighting. The median number of transit measurements was $77$.

We modeled the DR4 epoch astrometry
using the \texttt{gaiamockplus} code.\footnote{Available at \url{github.com/CalebLammers/gaiamockplus} and built on \texttt{gaiamock} \citep{ElBadry2024}.} Our planet search had two stages: a periodogram search followed by nested sampling for promising candidates. The search began with a circular-orbit periodogram, calculated for periods spanning $10$ to $10^4$~days and taking advantage of the linearity of the astrometric model \citep{Wright2009, ElBadry2024}. For a fixed period and zero eccentricity, the along-scan displacement $\eta$ is a linear function of nine parameters:  the parallax,  the RA and Dec offsets and proper motions, and the four Thiele-Innes elements. For each of the $20$ most significant periodogram peaks, we performed a second round of linear optimization on a grid of six eccentricities and $36$ orbital phases. Finally, the best $48$ solutions were refined with a Nelder-Mead nonlinear optimizer. This procedure is implemented in the ``periodogram multistart'' optimizer of \texttt{gaiamockplus}.

For systems with high-significance periodogram peaks, we performed orbit fitting with the \texttt{dynesty} nested sampling code \citep{Speagle2020}. We employed a static nested sampler with $1000$ live points, multi-ellipsoid bounding, and random-direction slice sampling. Sampling was stopped when the estimated remaining contribution to the log-evidence fell below $\Delta\ln Z\,{=}\,1$. We sampled nine parameters: parallax, period, planet mass, eccentricity, argument of periastron, longitude of the ascending node, inclination, mean longitude, and astrometric jitter. The remaining four parameters (two position offsets and two proper-motion components) enter the model linearly and were handled analytically. We adopted log-uniform priors on orbital period and planet mass, a uniform prior on $\cos i$, a $\beta(0.867,\,3.03)$ prior on eccentricity \citep{Kipping2013}, and uniform priors on the remaining parameters.

\begin{figure}
\centering
\includegraphics[width=0.475\textwidth]{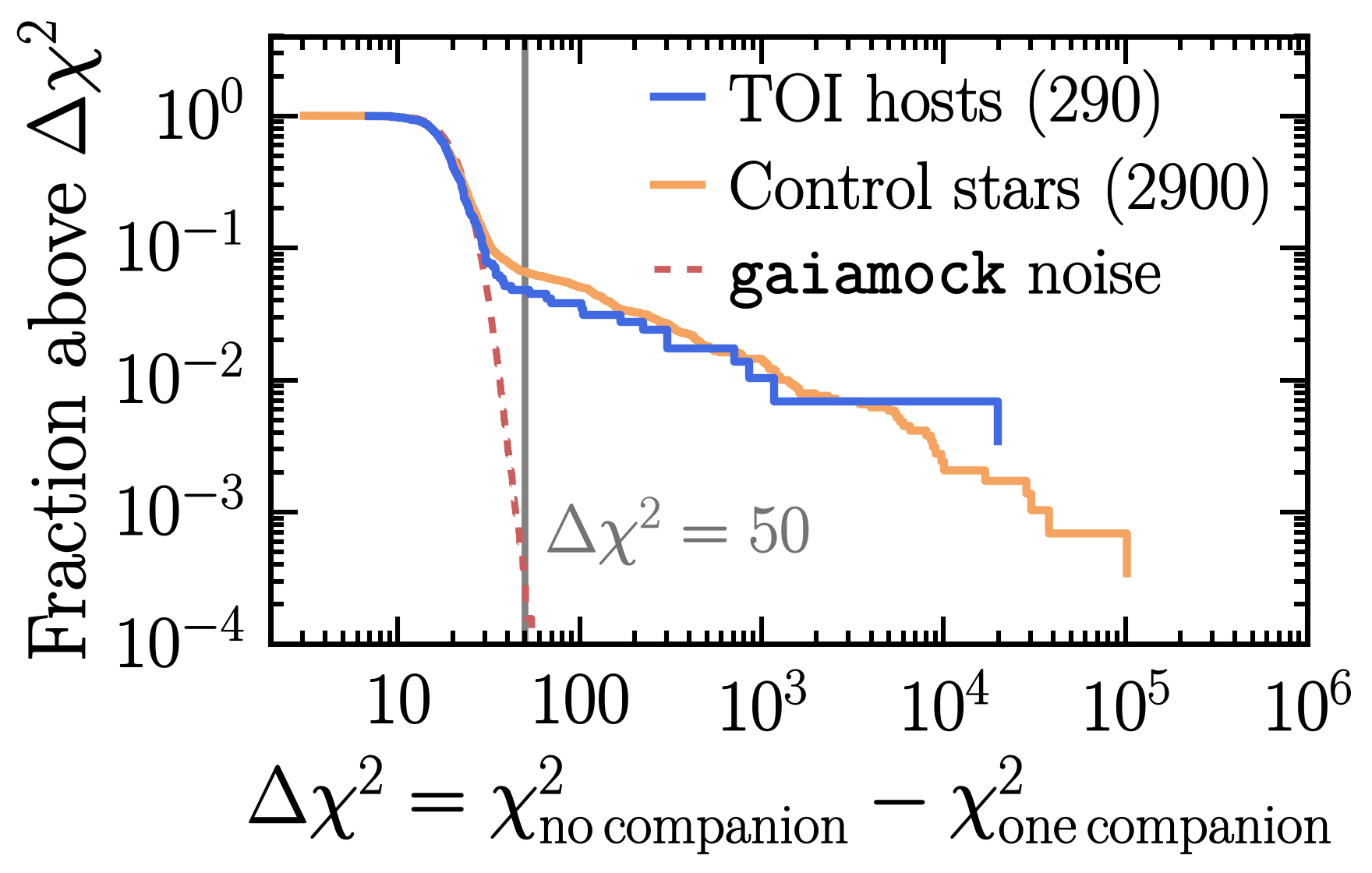}
\caption{Cumulative distribution of companion detection significances ($\Delta \chi^2$) for the TOI hosts and control stars. For $\Delta \chi^2\,{\lesssim}\,25$, the TOI and control distributions match closely, and agree with predictions based on the noise model of the \texttt{gaiamock} code \citep{ElBadry2024}. For $\Delta \chi^2\,{\gtrsim}\,50$, the cumulative $\Delta \chi^2$ distribution changes qualitatively and \texttt{gaiamock} predicts a false-positive rate of ${\lesssim}\,0.03$\%. The data imply a mild excess of stellar binaries in the control sample, presumably due to an imperfect binary-removal procedure.}
\label{fig:chi2_statistics}
\end{figure}

We selected giant-planet candidates according to three criteria:
\begin{enumerate}
    \item the best-fit one-companion model is favored over the no-companion model by $\Delta \chi^2\,{>}\,50$;
    
    \item the posterior probability that the orbital period exceeds $400$~days is greater than $90$\%;
    
    \item the posterior probability that the companion mass is below $30~M_\mathrm{J}$ is greater than $90$\%.
    
\end{enumerate}
For the first criterion, $\Delta \chi^2$ was calculated after introducing enough excess astrometric noise that the best-fit one-companion model has $\chi^2\,{=}\,N_\mathrm{dof}$. The threshold of $50$ was chosen empirically, based on the distribution of $\Delta\chi^2$ values obtained from the DR4 astrometry (Figure~\ref{fig:chi2_statistics}). To estimate the probability of a spurious companion detection arising from astrometric noise, we simulated DR4 astrometry for the TOI and control stars with \texttt{gaiamock} \citep{ElBadry2024}, assuming all stars were single and generating $10$ realizations of the noise for each star. The agreement between the simulations and the real data at low $\Delta\chi^2$ is reassuring. According to these simulations, the probability of obtaining $\Delta\chi^2 > 50$ from noise alone is ${\lesssim}\,0.03\%$ per star (fewer than one spurious detection in the entire sample).

\begin{figure*}
\centering
\includegraphics[width=0.95\textwidth]{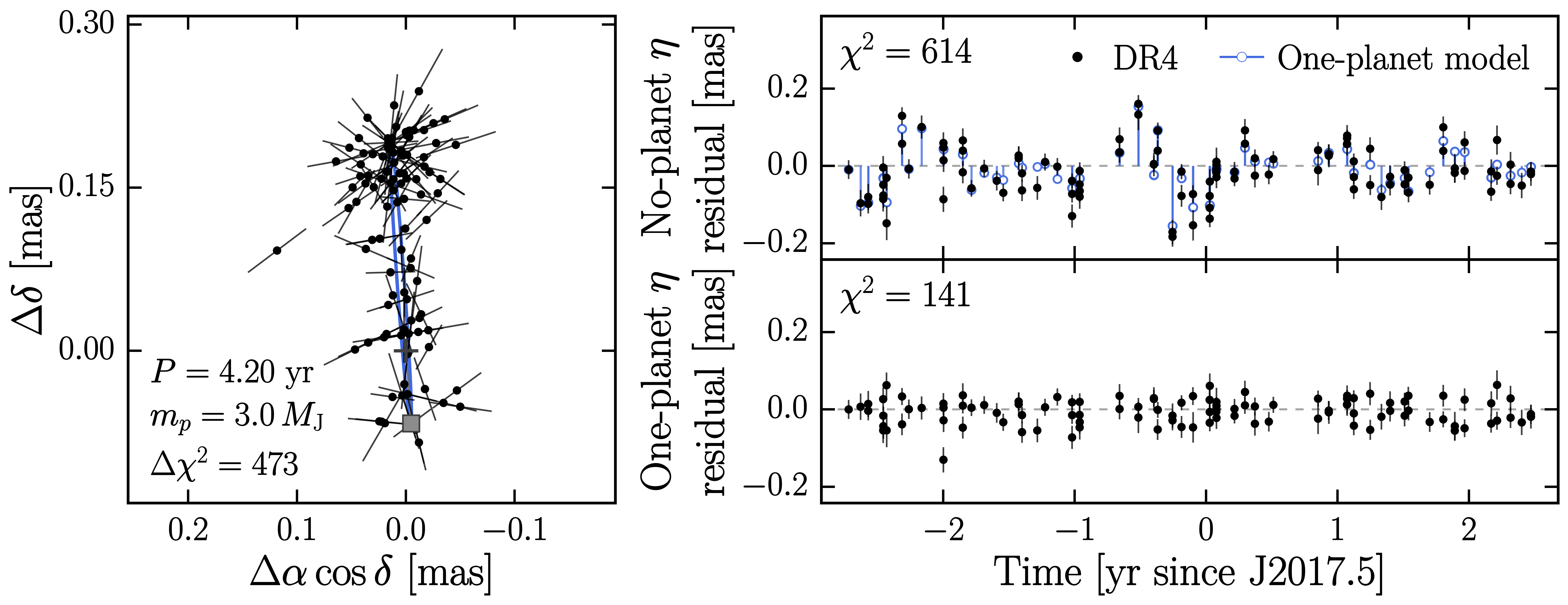}
\caption{{\it Gaia} DR4 astrometry for TOI-1260. This star hosts three small planets ($R_p\,{\lesssim}\,4\,R_\oplus$) with orbital periods of $3.1$, $7.5$, and $17$~days. {\it Gaia} detected a high-significance $2.9\,{\pm}\,0.2\,M_\mathrm{J}$ planet candidate on a $1538^{+146}_{-88}$\,day orbit inclined by $89\,{\pm}\,3^\circ$. The left panel shows the best-fit on-sky orbit (blue) and the along-scan residuals relative to the no-orbit model, converted to $\Delta$RA and $\Delta$Dec using the orbit solution. The top right panel shows {\it Gaia}'s along-scan measurements. The bottom right panel shows the residuals after subtracting the best-fit Keplerian orbit, which reduces the $\chi^2$ by $473$ relative to the no-orbit model. The astrometric uncertainties were somewhat underestimated ($\chi^2\,{=}\,141$, $N_\mathrm{dof}\,{=}\,94$); the fitted excess astrometric noise term is $\sigma_\mathrm{ast}\,{=}\,0.017\,{\pm}\,0.004$\,mas.}
\label{fig:TOI_example}
\end{figure*}

The second criterion focuses our search on outer giants, and weeds out the spurious orbital solutions commonly found at periods of one year and at aliases of {\it Gaia}'s scanning period (e.g., $91$, $31$, $47$~days; \citealt{Arenou2026}). The third criterion guards against misinterpreting astrometric accelerations induced by long-period stellar companions as planetary signals.

An example of the outcome of our orbit-fitting procedure is shown in Figure~\ref{fig:TOI_example}. The astrometry for TOI-1260, a star hosting three small confirmed transiting planets, reveals a clear orbital signal consistent with a $3.0~M_\mathrm{J}$ planet on a $4.2$~yr orbit. This candidate was also identified independently in the {\it Gaia} team's analysis of the DR4 data (Gaia-ASOI-00114; \citealt{Sozzetti2026}).

\subsection{{\it Gaia}'s candidates}
\label{sec:candidates}

\begin{figure*}
\centering
\includegraphics[width=0.95\textwidth]{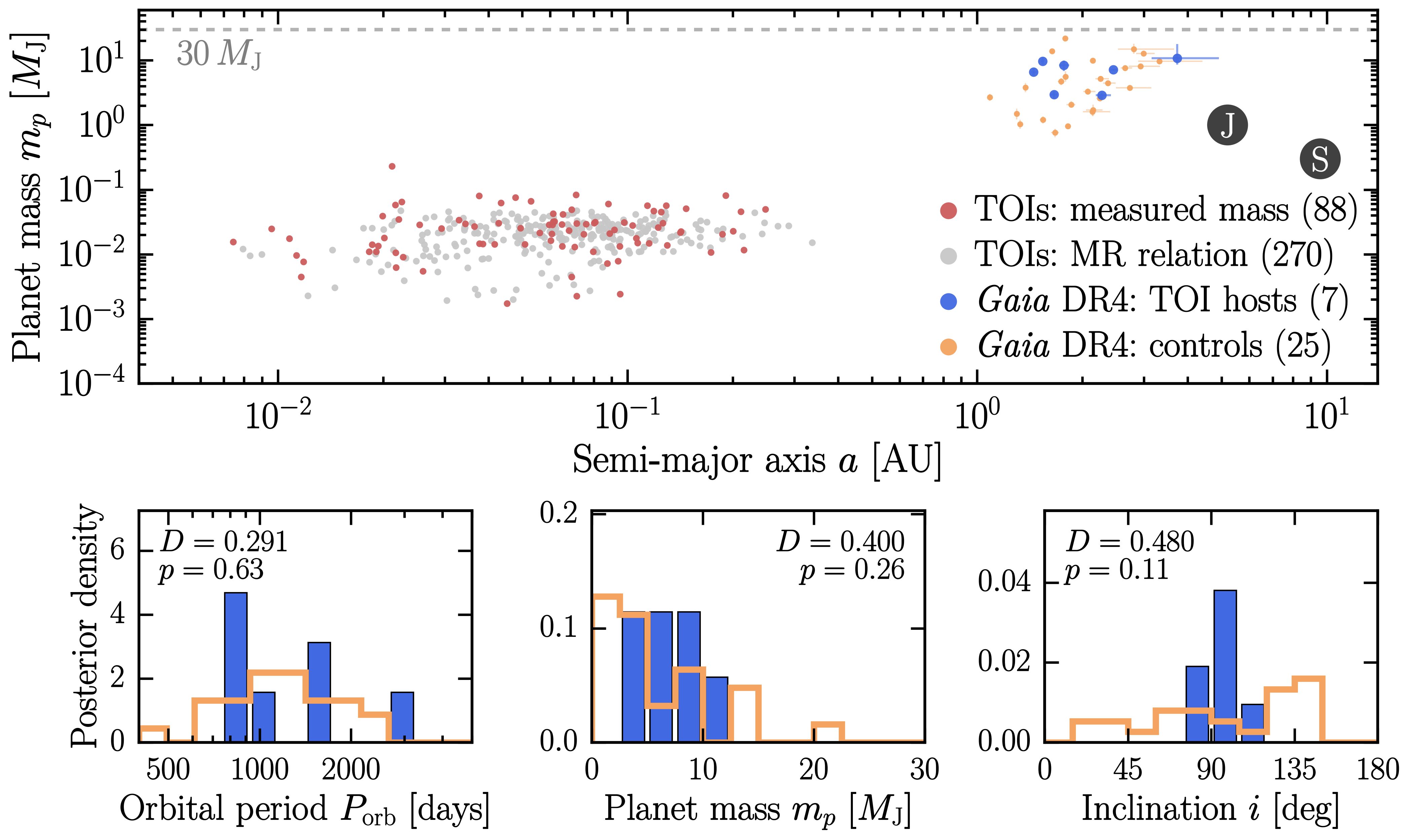}
\caption{Masses and semi-major axes of the TOI planets and {\it Gaia} planet candidates. We found planet candidates around $7$ of the TOI stars and $25$ of the control stars. The {\it Gaia} candidates have semi-major axes $a\,{\approx}\,1$\,--\,$4$\,AU and masses $m_p\,{\approx}\,1$\,--\,$15\,M_\mathrm{J}$. Error bars are shown for the {\it Gaia} planets to illustrate that ${\approx}\,2$\,AU planets generally have tight constraints, whereas planets farther out have more uncertain masses and orbits. The bottom row shows histograms of the properties of the {\it Gaia} candidates around the TOI stars (blue) and control stars (orange). The most apparent difference between the distributions is in orbital inclinations; {\it Gaia} candidates around TOI hosts tend to have $i\,{\approx}\,90^\circ$, as expected if their orbits are nearly coplanar with those of their inner companions.}
\label{fig:mass_semi_a}
\end{figure*}

Large astrometric signals ($\Delta \chi^2\,{>}\,50$) were somewhat more common among the control stars than the TOI stars ($6.6$\% versus $4.5$\%; Figure~\ref{fig:chi2_statistics}). Many of these signals are best fitted by orbits with periods longer than the DR4 baseline, resulting in poorly constrained periods and companion masses. These systems are probably binaries that escaped our binary-removal procedure. Most are readily distinguished from planetary systems by our candidate selection criteria. Furthermore, a residual close-binary fraction in the control sample of a few percent would have little effect on our results through the suppression of planet occurrence in close binaries (Appendix~\ref{sec:stellar_companions}).

\begin{figure*}
\centering
\includegraphics[width=0.95\textwidth]{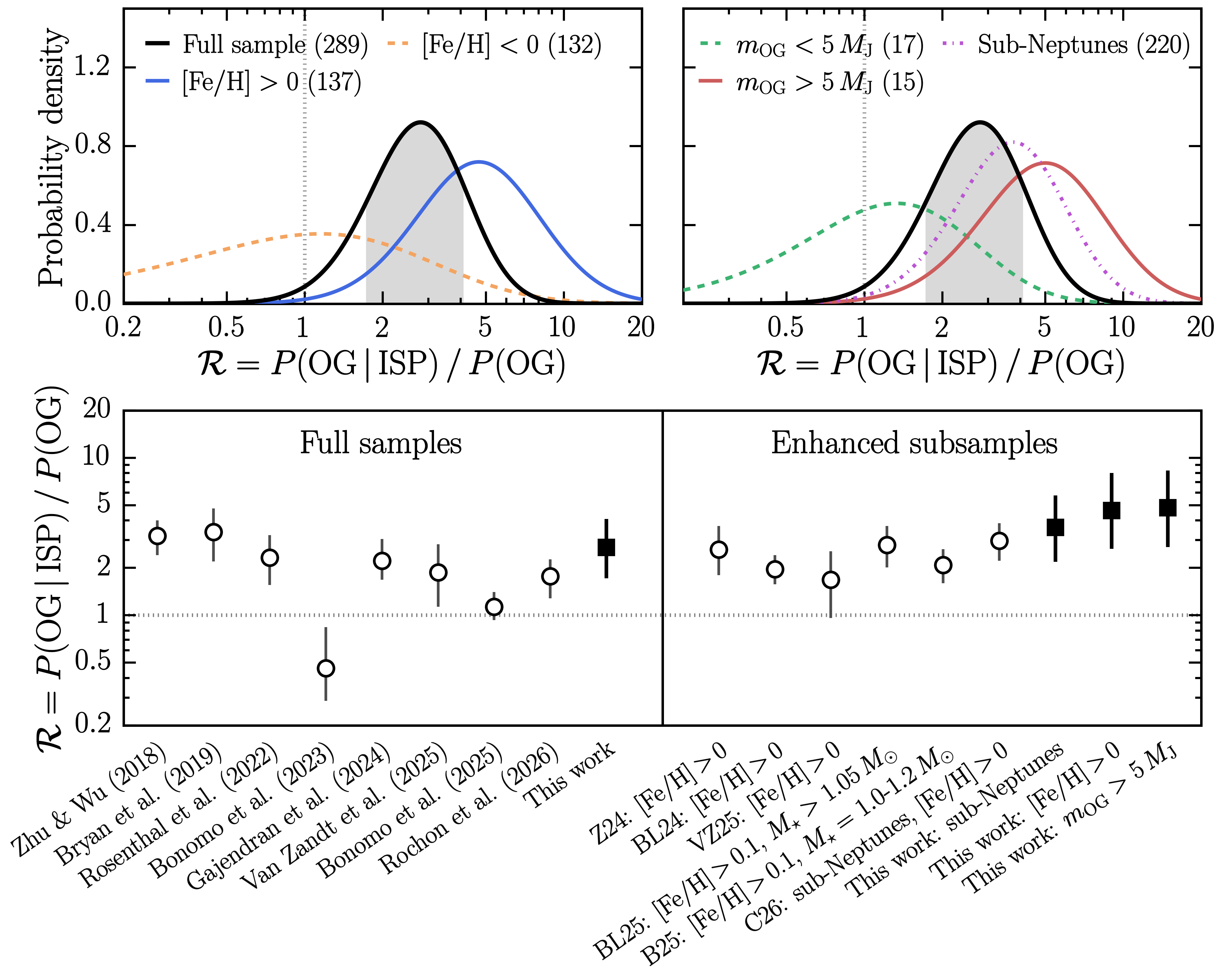}
\caption{Constraints on the outer-giant enhancement factor $\mathcal{R}\,{=}\,P(\mathrm{OG}\,{|}\,\mathrm{ISP})/P(\mathrm{OG})$. Using the full sample of TOIs and their matched control stars, $\mathcal{R}\,{=}\,2.7^{+1.4}_{-1.0}$ and $P(\mathcal{R}\,{>}\,1)\,{=}\,98$\%. The results for subsamples with different stellar and planet properties are shown in the top left and right panels, respectively, and constraints are listed in Table~\ref{tab:R_values}. Metal-rich stars and stars hosting sub-Neptunes, instead of super-Earths, show evidence for a more significant enhancement. Stars with high-mass outer giants ($m_\mathrm{OG}\,{>}\,5\,M_\mathrm{J}$) also show evidence for extra enhancement. Results from prior studies are summarized in the bottom panel.}
\label{fig:occ_rates}
\end{figure*}

As a further safeguard against misidentifying stellar companions as planets, we examined the positions of the candidate host stars in the {\it Gaia} color-magnitude diagram relative to the single-star and twin-binary curves shown in Figure~3 of \citet{Segransan2026}. This comparison flagged three likely twin binaries: TOI-970 and one of its matched control stars, and a control star belonging to a different TOI. We discarded TOI-970, its ten control stars, and the other likely twin binary in the subsequent analysis.

Our search yielded giant-planet candidates around seven TOI stars and $25$ control stars. Their masses are predominantly between $1$ and $15~M_\mathrm{J}$ and their semi-major axes are mainly between $1$ and $4$~AU (Figure~\ref{fig:mass_semi_a}). The orbital inclination is the only observable for which there may be an appreciable difference between the two samples, although the statistical evidence for this difference is weak; a two-sample KS test yields $p\,{=}\,0.11$. All seven candidates around TOI stars have nearly edge-on orbits, consistent with the expectation of approximate coplanarity between the inner and outer planets \citep[see also][]{Segransan2026, Dai2026, EspinozaRetamal2026, Masuda2026}.

Most of our planet candidates ($4$ out of $7$ around TOIs, $19$ out of $25$ around control stars) were also identified in the {\it Gaia} team's analysis of the DR4 data \citep{Sozzetti2026}. The candidates missing from the {\it Gaia} catalog have weaker astrometric signals, with a median $\Delta \chi^2$ of $90$, as compared with $300$ for those in the catalog. The three TOIs with new planet candidates are TOI-1130, TOI-4171, and TOI-969 (which is known to host an outer giant).

\subsection{The outer-giant enhancement factor}
\label{sec:R_factor}

The goal of our analysis was to determine whether outer giant planets are more or less common around stars hosting small inner planets than around otherwise similar stars in the field. We sought to measure the occurrence rate ratio
\begin{equation}
    \mathcal{R} \equiv \frac{P(\mathrm{OG}\,{|}\,\mathrm{ISP})}{P(\mathrm{OG})}.
\end{equation}
The individually matched control stars allowed us to circumvent the need to model {\it Gaia}'s planet-detection efficiency explicitly. To the extent that the TOI and matched control stars offer similar sensitivity to outer giants, and that the distributions of the giants' masses and orbital parameters are similar in the two populations, the ratio of detection rates should approximate the ratio of occurrence rates.

More formally, let $s$ be a set of stars consisting of a TOI star and its $n_s$ matched control stars, and let $p_s$ be the probability of detecting an outer giant around any one of the control stars. The corresponding detection probability for the TOI star is $\mathcal{R}\,p_s$. In the limit of small detection probabilities, the numbers of detections around the TOI star and its matched control stars can be approximated as independent Poisson variables with means $\mathcal{R}\,p_s$ and $n_s\,p_s$. Then, for a fixed number of detections $T_s$ within the set, the number of detections around the TOI star follows a binomial distribution with $T_s$ trials and a success probability
\begin{equation}
\frac{\mathcal{R}\,p_s}{\mathcal{R}\,p_s + n_s p_s} =
\frac{\mathcal{R}}{\mathcal{R} + n_s}.
\end{equation}
The unknown probability $p_s$ drops out of the calculation. Thus, the detection probabilities can vary significantly from one matched set to another without affecting the inference of $\mathcal{R}$. The likelihood function for $\mathcal{R}$ is 
\begin{equation}
\label{eq:likelihood}
    \mathcal{L}(\mathcal{R}) = \prod_{s\,:\,T_s>0} \binom{T_s}{k_{\mathrm{h},s}}
    \left(\frac{\mathcal{R}}{\mathcal{R}+n_s}\right)^{k_{\mathrm{h},s}}
    \left(\frac{n_s}{\mathcal{R}+n_s}\right)^{k_{\mathrm{c},s}},
\end{equation}
where $k_{\mathrm{h},s}$ is unity if the TOI has a {\it Gaia} detection and zero otherwise, $k_{\mathrm{c},s}$ is the number of detections amongst the $n_s$ matched control stars, and $T_s\,{=}\,k_{\mathrm{h},s}\,{+}\,k_{\mathrm{c},s}$. Sets without detections ($T_s\,{=}\,0$) do not contribute to the likelihood function.

Figure~\ref{fig:occ_rates} shows the posterior of $\mathcal{R}$, derived using a log-uniform prior. The full sample shows evidence for enhancement: $\mathcal{R}\,{=}\,2.7^{+1.4}_{-1.0}$, with a posterior probability of $98$\% that $\mathcal{R}>1$. Motivated by the Doppler survey results, we also investigated subsets of our sample defined by stellar and planetary properties (results summarized in Table~\ref{tab:R_values}). Among the $137$ TOI stars with super-solar {\it Gaia} metallicities, there were six detections of outer giants, compared with eight detections amongst their $772$ super-solar control stars. For this subset, we measured $\mathcal{R}\,{=}\,4.6^{+3.4}_{-2.0}$ (see Figure~\ref{fig:occ_rates}), with a posterior probability of $99.5$\% that $\mathcal{R}>1$.

We also investigated whether the enhancement depends on the nature of the inner planets, distinguishing between super-Earths and sub-Neptunes using the boundary defined in Equation~(11) of \citet{Ho&VanEylen2023}. For TOI stars hosting super-Earths, we found no evidence for an enhancement ($\mathcal{R}\,{=}\,1.3^{+2.4}_{-0.9}$), whereas for sub-Neptune hosts we found $\mathcal{R}\,{=}\,3.6^{+2.2}_{-1.4}$, with a $99$\% posterior probability that $\mathcal{R}\,{>}\,1$. The $19$ systems containing both a super-Earth and a sub-Neptune were excluded from this calculation.

Lastly, we explored the connection between $\mathcal{R}$ and the outer giant's mass. We split the sample at $5~M_\mathrm{J}$, near the center of the companion mass distribution (top right panel of Figure~\ref{fig:occ_rates}). For lower-mass planets, we did not find compelling evidence for an enhancement, based on two detections around TOI stars and $15$ around control stars (Table~\ref{tab:R_values}). For higher-mass giants, we found a large enhancement, $\mathcal{R}\,{=}\,4.8^{+3.5}_{-2.1}$, with a $99.4$\% probability that $\mathcal{R}\,{>}\,1$. This result is based on five detections around TOI stars and ten around control stars. This implies a stronger association between inner small planets and massive outer giants, although the small number of detections precludes a firm conclusion.

\section{Discussion}
\label{sec:discussion}

Below, we compare our results with earlier work, discuss possible biases, and summarize our conclusions.

\subsection{Comparing with earlier work}
\label{sec:comparison}

A compilation of $\mathcal{R}$ measurements from the literature is included in Figure~\ref{fig:occ_rates}.\footnote{In some instances, authors did not report $\mathcal{R}$ explicitly, but enough information was provided for us to calculate it.} A comparison between these prior results and our results is subject to the caveat that different studies have adopted different operational definitions of inner small planets and outer giants, and have been sensitive to different ranges of planetary masses and orbital periods. Nonetheless, the comparison is informative: our measurement of $\mathcal{R}$ is consistent with the upper end of the range of values from the Doppler-based studies.

Several Doppler analyses have found evidence that the association between inner small planets and outer giants is strongest for metal-rich stars \citep{Zhu2024, Bryan&Lee2024, Bryan&Lee2025, Bonomo2025}. Our results are consistent with this finding. We measured an enhancement factor for metal-rich stars that agrees, within the uncertainties, with the factor of ${\approx}\,3$ reported in previous work (Figure~\ref{fig:occ_rates}). Our results are also consistent with the Doppler-based finding of \citet{Chen2026} that the association is stronger for hosts of sub-Neptunes than for hosts of super-Earths.

The closest analog of our experiment was performed by \citet{Rochon2026}, who attempted to measure $\mathcal{R}$ using the astrometric information available in {\it Gaia} DR2 and DR3. Their measurement of $\mathcal{R}\,{=}\,1.77\,{\pm}\,0.49$ is roughly consistent with ours, although they found little evidence for a dependence on host-star metallicity or inner-planet type. The availability of time-series astrometry in DR4 is an important advantage that allowed us to characterize individual companion orbits and exercise greater control over contamination due to stellar binaries and spurious astrometric signals.

Another useful comparison is with \citet{LefevreForjan2025}, who used Doppler-detected outer giants to study the dependence of $\mathcal{R}$ on the mass of the outer giant. They reported a strong enhancement for Saturn-mass planets and little, if any, enhancement for super-Jupiters (${\approx}\,3\,M_\mathrm{J}$). On the surface, this finding seems to conflict with our results. However, the two studies probe different ranges of companion mass, with {\it Gaia} offering greater sensitivity to the intrinsically rare population of planets $5$\,--\,$10$ times as massive as Jupiter. It would be interesting to establish whether the association varies non-monotonically with outer-giant mass, or whether the apparent discrepancy is attributable to small-number statistics or differences in sample selection.

\subsection{Potential biases}
\label{sec:biases}

Could the {\it Gaia} detections be swamped by false positives? It seems unlikely, for three reasons. First, nearly all the candidate host stars have {\it Gaia} colors and luminosities consistent with those of single stars. Second, three of the planets identified in our search (around TOI-969, TOI-6006, and HD 181433) were previously known. Third, the stars with {\it Gaia} detections tend to be metal-rich, as expected from the well-established correlation between giant-planet occurrence and stellar metallicity \citep{Fischer&Valenti2005, Petigura2018, Segransan2026}. The median metallicities of the TOI and control stars with detections are ${+}\,0.29$ and ${+}\,0.11$~dex, respectively, as compared with $0.0$~dex for the full stellar sample. Although we cannot rule out the possibility of greater contamination among the control-star detections, we note that this would bias our estimate of $\mathcal{R}$ downward, and imply that the real enhancement factor is larger than we have inferred. As a further check, we restricted our analysis to the candidates also identified by the {\it Gaia} team (four out of seven TOI stars and $19$ out of $25$ control stars). For this subset, we obtained $\mathcal{R}\,{=}\,2.0^{+1.4}_{-0.9}$, consistent with the result based on the full set of detections.

\begin{table}
\centering
\caption{Constraints on the Enhancement Factor $\mathcal{R}$}
\label{tab:R_values}
\begin{tabular}{lccc}
\hline\hline
Sample & $\mathcal{R}$ & $P(\mathcal{R}\,{>}\,1)$ & Significance \\
\hline
Full sample & $2.7^{+1.4}_{-1.0}$ & $0.981$ & $2.1\sigma$ \\
$[\mathrm{Fe/H}] > 0$ & $4.6^{+3.4}_{-2.0}$ & $0.995$ & $2.6\sigma$ \\
Sub-Neptune systems & $3.6^{+2.2}_{-1.4}$ & $0.991$ & $2.4\sigma$ \\
$m_{\rm OG} > 5\,M_{\rm J}$ & $4.8^{+3.5}_{-2.1}$ & $0.994$ & $2.5\sigma$ \\
\hline
$[\mathrm{Fe/H}] \leq 0$ & $0.9^{+1.6}_{-0.6}$ & $0.46$ & $-0.1\sigma$ \\
Super-Earth systems & $1.3^{+2.4}_{-0.9}$ & $0.58$ & $0.2\sigma$ \\
$m_{\rm OG} < 5\,M_{\rm J}$ & $1.1^{+1.2}_{-0.7}$ & $0.57$ & $0.2\sigma$ \\
\hline
\end{tabular}
\end{table}

Another potential source of bias is the difference in the orbital inclination distribution of the outer giants. Whereas the giants that exist around control stars are expected to have nearly isotropic orbital orientations, those around TOI stars preferentially have nearly edge-on orbits (Figure~\ref{fig:mass_semi_a}). This generally reduces the detectability of the astrometric signals due to giants around TOI stars \citep[e.g.,][]{Arenou2023, ElBadry2024}. To quantify this bias, we artificially changed the orbital inclination of each of the detected companions around control stars to $90^\circ$ and recalculated $\Delta \chi^2$, holding the other orbital parameters fixed. For three of the $25$ companions, $\Delta \chi^2$ fell below our detection threshold of $50$. Upon omitting these three detections, we obtained $\mathcal{R}\,{=}\,3.1^{+1.6}_{-1.1}$. This experiment suggests that the inclination bias is relatively minor and causes the inferred enhancement factor to be slightly lower than the true factor.

Could false-positive TOIs influence the result? We detected outer giants around four of the $104$ TOI stars with confirmed inner planets and three of the $185$ stars with only planet candidates. Restricting our analysis to the confirmed subset, $\mathcal{R}\,{=}\,4.8^{+4.0}_{-2.3}$. This result is reassuring, insofar as the conclusion of a positive association does not depend on the inclusion of unconfirmed TOIs, although the confirmed subset of TOIs may be subject to additional selection effects related to the decisions of follow-up observers.

In short, although the magnitudes of these systematic biases are difficult to quantify, our investigations suggest that the most plausible biases are modest and would tend to reduce, rather than produce, the inferred positive association.

\subsection{Interpreting the enhancement factor}

It is important to bear in mind that our control stars represent the field population selected without regard to the detection of inner planets, rather than a population that is known to lack inner planets. If $P(\mathrm{ISP})$ is the fraction of field stars hosting inner small planets, then
\begin{equation}
    \mathcal{R}' \equiv \frac{P(\mathrm{OG}\,{|}\,\mathrm{ISP})}{P(\mathrm{OG}\,{|}\,\mathrm{no~ISP})} = \frac{\mathcal{R}(1 - P(\mathrm{ISP}))}{1 - P(\mathrm{ISP})\mathcal{R}}.
\end{equation}
For a positive association ($\mathcal{R}\,{>}\,1$), as found in our study and others, the contrast between stars with and without inner small planets is even larger than the enhancement relative to field stars. Bayes' theorem also gives $P(\mathrm{ISP}\,{|}\,\mathrm{OG})\,{=}\,\mathcal{R}\,P(\mathrm{ISP})$. For illustration, if $30$\% of field K dwarfs host inner small planets, our measurement would suggest that a large majority of K~dwarfs with outer giants also host inner small planets. An accurate determination of $\mathcal{R}'$ would require a reliable estimate of $P(\mathrm{ISP})$ for the same definitions of the stellar sample and planet types used in our study.

\subsection{Conclusions}
\label{sec:conclusion}

We used {\it Gaia} DR4 time-series astrometry to investigate the association between inner small planets and outer giant planets. We searched for outer giants around approximately 300 K~dwarfs with small transiting planets and planet candidates identified by {\it TESS}, and a tenfold larger sample of matched control stars.
Our main findings were:
\begin{itemize}

    \item We identified astrometric giant planet candidates around seven TOI stars and $25$ control stars, with masses mainly in the range $1$ to $15~M_\mathrm{J}$ and semi-major axes between $1$ and $4$~AU. The elevated metallicities of their host stars, and the tendency for the outer giants around TOI stars to have nearly edge-on orbits, lend credibility to the astrometric detections.

    \item Outer giants are more common around stars with small inner planets than around otherwise similar field stars. We measured an enhancement in the occurrence rate of $\mathcal{R}\,{=}\,2.7^{+1.4}_{-1.0}$, providing independent support for the positive association inferred from Doppler surveys.
    
    \item Our results suggest that the association is particularly strong for metal-rich stars and stars hosting inner sub-Neptunes as opposed to super-Earths, consistent with previous Doppler-based studies. A new result is the increased strength of the association for stars with especially massive outer giants (${\gtrsim}\,5\,M_\mathrm{J}$), for which we measured $\mathcal{R}\,{=}\,4.8^{+3.5}_{-2.1}$.
    
\end{itemize}

The positive association between small inner planets and outer giants, especially super-Jupiters, provides an interesting constraint on planet formation theory. In models where inner planets form in situ from a reservoir of planetesimals \citep[e.g.,][]{Hansen&Murray2012, Chiang&Laughlin2013}, it seems natural to expect a weaker association than is observed. In other models, giant planets suppress the formation of inner planets by hindering the migration of planetary embryos or the inward flow of solids in the protoplanetary disk \citep{Izidoro2015, Lambrechts2019, Schlecker2021}. Our results suggest that such inhibitory effects, if present, are outweighed by other factors favoring the formation of both types of planets. The formation of a several-Jupiter-mass planet in the outer reaches of a planetary system is evidently compatible with the assembly of a system of small inner planets.

One possibility is that protoplanetary disks with large inventories of solid material are conducive to the formation of both inner small planets and outer giants \citep{Chachan&Lee2023}. Alternatively, giant planets might actively facilitate the formation of inner small planets, for example through secular resonances that transport planetesimals inward \citep{Best2024}. Whether the outer giants directly promote the formation of inner small planets, or merely serve as indicators of favorable conditions for planet formation in general, remains an important open question.

\begin{acknowledgments}

We are grateful to the {\it Gaia} team for producing a dataset of remarkable scientific value. We thank Yurou Liu for helpful discussions. C.L. acknowledges support from a Natural Sciences and Engineering Research Council of Canada (NSERC) Postgraduate Scholarship. J.I.E.-R.\ acknowledges support from the Heising-Simons Foundation 51 Pegasi b Fellowship.

This work has made use of data from the European Space Agency (ESA) mission Gaia (\url{https://www.cosmos.esa.int/gaia}), processed by the Gaia Data Processing and Analysis Consortium (DPAC, \url{https://www.cosmos.esa.int/web/gaia/dpac/consortium}). Funding for the DPAC has been provided by national institutions, in particular the institutions participating in the Gaia Multilateral Agreement.

We are pleased to acknowledge that the work reported in this paper was substantially performed using the Princeton Research Computing resources at Princeton University, which is a consortium of groups led by the Princeton Institute for Computational Science and Engineering (PICSciE) and the Office of Information Technology’s Research Computing.

Anthropic’s AI tool ``Claude Opus 5.5'' was used for code development and literature review. AI-generated content was reviewed and edited by the authors, who take responsibility for the content of this manuscript.

\end{acknowledgments}

\appendix
\restartappendixnumbering

\section{Close stellar companions}
\label{sec:stellar_companions}

Stellar companions are a serious possible confounder. Close-in planets are known to be less common around stars with binary companions within ${\lesssim}\,200$\,AU \citep[e.g.,][]{Kraus2016, MoeKratter2021, Ziegler2021, Ziegler2026}. As a result, field stars are more likely to have close stellar companions than TOI host stars. If close companions are also associated with a lower occurrence of outer giant planets, an excess of close binaries in the control sample would increase the measured value of $P(\mathrm{OG}\,{|}\,\mathrm{ISP})/P(\mathrm{OG})$, even if outer giants and small inner planets have no direct effects on each other. Suppose a fraction of stars $F$ are unable to host small inner planets or outer giants due to a close companion. Suppose further that in the complementary fraction $1\,{-}\,F$ of stars, small inner planets and outer giants are uncorrelated. Then,
\begin{equation}
    \label{eq:close_comp_enh}
    \frac{P(\mathrm{OG}\,{|}\,\mathrm{ISP})}{P(\mathrm{OG})} = \frac{P(\mathrm{OG}\,{|}\,\mathrm{no~close~companion})}{(1-F)\, P(\mathrm{OG}\,{|}\,\mathrm{no~close~companion})}
    = \frac{1}{1 - F}.
\end{equation}
For $F\,{\approx}\,0.43$ \citep{MoeKratter2021}, this corresponds to a factor of $1.8$ enhancement, comparable to what has been reported in prior studies, whose field rates might have been affected by close binaries.

\begin{figure*}
\centering
\includegraphics[width=0.95\textwidth]{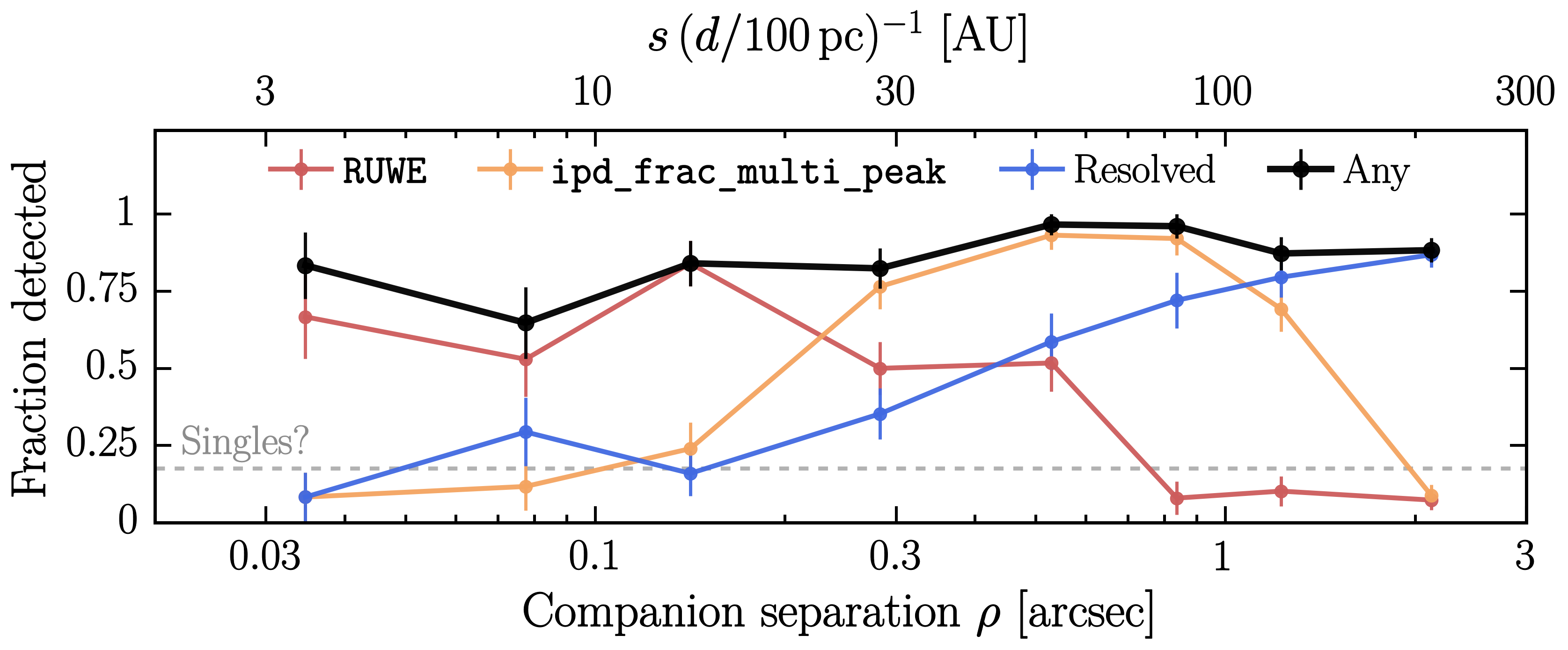}
\caption{{\it Gaia} DR4's sensitivity to close stellar companions around TOI stars. The curves show {\it Gaia}'s completeness to stellar companions around $278$ TOIs with speckle-imaged companions. Excess astrometric noise (\texttt{RUWE}) is indicative of AU-scale companions; multiple peaks in a source's scan window (\texttt{ipd\_frac\_multi\_peak}) can identify companions at tens of AU; companions at ${\gtrsim}\,100$\,AU are generally resolved. Together, these {\it Gaia} data products identify $87$\% of the speckle-detected companions, with a false-positive rate of ${\lesssim}\,5$\%. We used this information to create a control sample with minimal close binaries.}
\label{fig:close_binaries}
\end{figure*}

To address this confounding factor, and thereby measure a quantity more closely tied to causal relationships between OGs and ISPs, we wanted to exclude close binaries from both the TOI and control samples. There are multiple {\it Gaia} data products that can be used to identify binaries: radial velocities readily detect the closest binaries (${\lesssim}\,1$\,AU), and astrometry and imaging efficiently detect wider binaries. We quantified {\it Gaia}'s ability to detect close companions by collecting a set of known companions to TOI stars from four sources: \citet{Ziegler2020}, \citet{Ziegler2021}, \citet{Lester2021}, and \citet{Howell2021}. The sample included $1200$ TOIs that underwent speckle imaging.
Within this sample are $278$ known stellar companions and $922$ non-detections. Figure~\ref{fig:close_binaries} shows the sensitivity of {\it Gaia} DR4 data to stellar companions in these systems, identified using three criteria:
\begin{enumerate}
    \item $\texttt{RUWE}\,{>}\,\max(1.4,~\texttt{RUWE}_\mathrm{max})$, where $\texttt{RUWE}_\mathrm{max}\,{=}\,\sqrt{1 + \left(\frac{\sigma_\mathrm{max}}{\sigma_\mathrm{fov}(G)} \right)^2}$,
    \begin{equation}
        \label{eqn:max_sigma}
        \sigma_\mathrm{max} \approx \frac{\alpha(m_p\,{=}\,30\,M_\mathrm{J};
        \, P_\mathrm{orb}\,{=}\,5.5\,\mathrm{yr})}{\sqrt{2}} \approx 0.62\,\mathrm{mas}
        \left(\frac{M_\star}{M_\odot}\right)^{-2/3}
        \left(\frac{d}{100\,\mathrm{pc}}\right)^{-1},
    \end{equation}
    and $\sigma_\mathrm{fov}(G)$ comes from Figure~A1 of \citet{Hernandez2026};
    \item $\texttt{ipd\_frac\_multi\_peak}\,{>}\,2$; or
    \item another source in the {\it Gaia} DR4 catalog with the same parallax (within $5\sigma$) and nearly the same
    sky position (within $3''$).
\end{enumerate}
The \texttt{RUWE} parameter quantifies how much {\it Gaia}'s astrometry deviates from the one-star fit \citep{Hernandez2026}. Equation~\ref{eqn:max_sigma} is the approximate root-mean-square of the along-scan positions due to a $30~M_\mathrm{J}$ planet with a face-on, $5.5$~yr orbit. \texttt{ipd\_frac\_multi\_peak} provides the percentage of CCD observations in which {\it Gaia}'s image parameter determination pipeline (IPD) detected multiple peaks, which is indicative of marginally resolved binaries \citep{Hernandez2026}.

Of the TOI stars known to have close companions from speckle imaging, $87$\% of them were flagged as possible binaries by at least one of these criteria (Figure~\ref{fig:close_binaries}). {\it Gaia}'s completeness is comparable from separations of $0.03''$ to $3''$. A total of $162$/$922$ ($17.6$\%) of the TOIs with speckle non-detections also satisfy at least one of these criteria. Some of them may truly be single stars, but about $70$\% of these systems show strong evidence for binarity by having an NSS solution, exhibiting RV variability, or having a resolved companion with a consistent parallax; evidently, in those cases, the companions were missed by speckle imaging. Thus, the fraction of cases in which single stars would be falsely flagged as binaries by our criteria is probably ${\lesssim}\,5$\%. Such a low false-positive rate would not affect our analysis other than by marginally shrinking the sample of TOI and possible control stars. Similarly, if only $5$\% of the stars remaining in the control sample have undetected close stellar companions, the enhancement factor would be overestimated by at most ${\approx}\,5$\% (Equation~\ref{eq:close_comp_enh}).

\bibliography{refs}{}
\bibliographystyle{aasjournalv7}

\end{document}